%% file: main.tex
\documentclass[pdflatex,sn-mathphys-num]{sn-jnl}
\usepackage{graphicx}%
\usepackage{multirow}%
\usepackage{amsmath,amssymb,amsfonts}%
\usepackage{amsthm}%
\usepackage{mathrsfs}%
\usepackage[title]{appendix}%
\usepackage{xcolor}%
\usepackage{textcomp}%
\usepackage{manyfoot}%
\usepackage{booktabs}%
\usepackage{algorithm}%
\usepackage{algorithmicx}%
\usepackage{algpseudocode}%
\usepackage{listings}%
\usepackage{subcaption}

\theoremstyle{thmstyleone}%
\theoremstyle{thmstyletwo}%

\theoremstyle{thmstylethree}%

\begin{document}

\title[Who Steers the Mobility Wheel?\\The Role of Policy and Geopolitics in Shaping Scientific Migration]{\centering Who Steers the Mobility Wheel? The Role of Policy and Geopolitics in Shaping Scientific Migration}

\author[1]{\fnm{Anju} \sur{Bhuiya}}\email{anjubhuiya27@gmail.com}

\author[1]{\fnm{Abhijnan} \sur{Chakraborty}}\email{chakraborty.abhijnan@gmail.com}

\author[1]{\fnm{Bivas} \sur{Mitra}}\email{bivasmitra@gmail.com}
\author[2]{\fnm{Akrati} \sur{Saxena}}\email{a.saxena@liacs.leidenuniv.nl}

\affil[1]{\orgname{Indian Institute of Technology Kharagpur}, \country{India}}
\affil[2]{\orgname{LIACS, Leiden University}, \country{The Netherlands}}

\abstract{Researchers move across institutions and countries as they build their careers, leaving traces of their mobility in publication affiliation records. Recent changes in immigration policies and research investments have renewed interest in how the geography of scientific mobility evolves. Understanding this requires tracing individual careers over decades and relating changes in destinations to research capacity and major policy and geopolitical events. However, bibliometric studies have mostly examined such events as isolated episodes, and few have analyzed research capacity and multiple events within a common longitudinal framework. 
Using OpenAlex publication records spanning 1970--2025, we reconstruct year-by-year country-affiliation trajectories for 4.5 million researchers across 228 countries. We classify researchers as non-mobile, emigrants, or returnees. We find that 79.9\% of researchers never migrate, and that mobile researchers show higher scientific performance. 
Researchers remain at their first international destination after the first move, with retention highest in China and lowest in the USA and the UK. Since the mid-1990s, destination countries have become more diversified, accompanied by a decline in US dominance. China's share of global researcher inflows rose from 3.3\% in 2000 to 16.7\% in 2020. Regions with higher R\&D intensity attract larger shares of mobile researchers. Shifts in mobility patterns also coincide with major geopolitical and policy developments. These findings highlight that scientific migration is shaped not only by individual career decisions but also by changing research, policy, and geopolitical environments.}


\maketitle
\input{Introduction/Introduction}
\input{Introduction/Related_Work}
\input{Dataset/Dataset}
\input{Method/Method}
\input{Result/Result}
\input{Discussion/Discussion}
\input{Discussion/Limitation}

\bmhead{Acknowledgements}
We used large language models solely for limited editorial assistance, including grammar correction, sentence refinement, and rephrasing. All experiments, analyses, interpretations, and the primary preparation of the manuscript were conducted entirely by the authors. 

\bibliography{Bibfile}

\end{document}

%% file: Introduction/Introduction.tex
\section{Introduction}\label{sec:introduction}
Human societies have always left traces of where people lived, moved, and settled.
Archaeological evidence, historical archives, and modern administrative and digital records -- all provide evidence of migration. People have also moved in pursuit of knowledge, carrying ideas and expertise across geographic boundaries. Scientific knowledge is shaped by this movement, as researchers change institutions and countries while building their careers. These movements are referred to as scientific mobility. These movements are also reflected in publication records, where changes in researchers' institutional affiliations provide evidence of their mobility across institutions and countries~\cite{laudel2003studying,scellato2012mobile,robinson2019many}.
The consequences of this researcher mobility have long been discussed through the concepts of \emph{brain drain} and \emph{brain circulation}~\cite{royal1963emigration,saxenian2005brain}. Early research emphasized the loss of scientific talent from countries of origin, while subsequent work highlighted how return migration and continued international connections can transform emigration into the circulation of expertise and human capital~\cite{zweig2006competing}. These perspectives show that the consequences of mobility depend not simply on whether researchers cross borders, but also on what happens afterwards: 
whether they stay abroad, return home, or move on to another destination.
The movement of research talent across borders is not always seamless.
Recent developments have introduced new barriers to the international movement of researchers.
In 2025, the United States sharply increased H-1B petition fees and tightened immigration rules, raising concerns about continued access to international scientific talent~\cite{hindu2026h1b,gilbert2025trump,witze202575}.
Other countries, by contrast, are expanding research investments and introducing more permissive immigration pathways to attract international researchers~\cite{science2025europe,canada2025talent,you2025china}. These contrasting developments raise a broader question: \textbf{how does the geography of scientific mobility change?}

History shows that scientific communities can be reshaped abruptly by major events. After the First World War, Allied scientists organized a boycott that excluded researchers from the former Central Powers from international associations and conferences until 1926. This isolation reduced access to foreign research and lowered the productivity of scientists who depended on it~\cite{iaria2018frontier}. 
Following the introduction of the Nazi government's civil service law in 1933, roughly 13--18\% of physicists, chemists, and mathematicians at German universities were dismissed~\cite{waldinger2012peer}. Most emigrated, often first to temporary refuges in Europe and later to the United States, the United Kingdom, Turkey, and Palestine~\cite{waldinger2010quality}. The collapse of the Soviet Union triggered another large wave of scientific emigration, with more than 1,000 Soviet mathematicians leaving the country, about 30\% of them for the United States~\cite{borjas2012collapse}.
More recently, Russia's full-scale invasion of Ukraine displaced a substantial share of the Ukrainian scientific workforce. 
An estimated 18.5\% of Ukrainian scientists had left the country by 2022, with the most research-active significantly more likely to be among them~\cite{de2023effects}. 
The war also redirected
collaboration, with co-authorship involving Russian institutions declining sharply while collaboration with countries such as Poland, Germany, and the United States increased~\cite{hladchenko2026international}. 

Evidence on these disruptions comes from diverse sources, including historical archives, surveys, and administrative records~\cite{waldinger2010quality,borjas2012collapse,de2023effects}, as well as policy-specific and population-specific analyses~\cite{kerr2010supply,glennon2024restrictions}. Although these sources provide valuable evidence on individual episodes, their differing scopes and data structures make systematic comparisons across historical periods difficult. Bibliometric affiliation records offer an opportunity to examine these changes through a common longitudinal perspective.

Bibliometric studies have increasingly leveraged publication-affiliation records to investigate international scientific mobility~\cite{laudel2003studying,moed2013studying,robinson2019many}. Longitudinal analyses have documented the geographical diversification of scientific mobility and the declining concentration of international researcher flows~\cite{czaika2018globalisation,yenilmez2026fifty}. Yet, characterizing these aggregate patterns does not establish how specific policy and geopolitical disruptions relate to changes in researcher destinations. For example, Yenilmez~\cite{yenilmez2026fifty} reconstructs global academic migration networks over five decades but identifies the examination of specific shocks as an avenue for future research. At the individual level, studies have classified researchers according to their mobility patterns, distinguishing migrants from travellers~\cite{robinson2019many} and examining emigration and return migration~\cite{zhao2022return}. However, evidence on international researcher mobility remains fragmented across different populations, observation periods, and dimensions of mobility. Consequently, the extent to which destination countries retain incoming researchers, facilitate their return, or experience onward migration remains insufficiently understood from a comparative, longitudinal perspective.

Beyond documenting these mobility patterns, the role of policy and geopolitical events in shaping international researcher mobility remains insufficiently examined. Such events have largely been studied in isolation.  
Event-oriented bibliometric studies examine a single episode in a single country, such as the Brexit referendum or Russian researcher migration~\cite{sanliturk2024homecoming,subbotin2021brain}, whereas determinant studies relate flows to R\&D resources, economic development, and visa restrictions as correlates over a pooled period~\cite{appelt2015factors,czaika2018globalisation,sanliturk2023global}. Few studies have therefore examined research capacity and multiple dated events together within a common longitudinal framework, which makes it difficult to assess whether such events recur as turning points in the geography of scientific mobility.
Understanding these mobility patterns also requires examining the structural and policy conditions associated with researcher destinations. Existing studies associate international researcher flows with R\&D resources, economic development, and visa restrictions~\cite{appelt2015factors,czaika2018globalisation,sanliturk2023global}, while event-oriented investigations focus on specific contexts, such as Brexit or Russian researcher migration~\cite{sanliturk2024homecoming,subbotin2021brain}. Although these studies provide evidence on mobility determinants and individual policy or geopolitical episodes, they do not establish how multiple historical events correspond to long-term changes in researcher destinations and subsequent career trajectories. This challenge is compounded by the nature of available migration data: while open bibliographic databases provide researcher-level affiliation records, publicly released scientific migration datasets generally report aggregated flows and rates rather than longitudinal individual career histories~\cite{akbaritabar2026bilateral}. Consequently, the relationships among destination patterns, post-migration career outcomes, research capacity, and policy and geopolitical disruptions remain insufficiently understood within a common analytical framework.

To address these limitations, we use OpenAlex, whose multidisciplinary coverage, author identifiers, publication-level affiliations, and open accessibility enable the reconstruction of researcher mobility trajectories over several decades~\cite{priem2022openalex}.  We build a dataset of 4.5 million researchers across 228 countries with publication records spanning 1970--2025, and reconstruct each researcher's year-by-year country-affiliation trajectory from their publication histories. Reconstructing long-term mobility trajectories from publication records also presents challenges associated with left- and right-censoring, as researchers may have begun their careers before the observation period or continued publishing beyond its end. To mitigate these effects, we focus on researchers with career spans of at least ten years. Using this dataset, we investigate three research questions:

\begin{description}
    \item[\textbf{RQ1}:] Where do mobile researchers go, and do they stay?
  \item[\textbf{RQ2}:] How has the geography of scientific mobility evolved over time?
  \item[\textbf{RQ3:}] Is destination attractiveness associated with research capacity?
  \item[\textbf{RQ4:}] Do shifts in mobility coincide with policy and geopolitical events?
\end{description}

To answer these research questions, we classify researchers into three mobility classes to characterize their international mobility patterns. For mobile researchers, we further examine the outcomes of their first international move, distinguishing among destination retention, return to home country, and onward migration. To investigate the association between research capacity and destination attractiveness, we compare regional R\&D expenditure with the corresponding shares of internationally mobile researchers. Finally, we examine changes in mobility patterns around four major historical developments: the collapse of the Soviet Union and the 1992 Soviet Scientists Immigration Act, the 2000 expansion and 2004 reversion of the US H-1B cap, China's 2008 Thousand Talents Program, and the tightening of H-1B adjudication in 2017.

%% file: Introduction/Related_Work.tex
\section{Related Work}\label{sec:related}

Bibliometric studies of scientific mobility infer international moves from changes in the affiliations reported in researchers' publications. \citet{laudel2003studying} first examined this approach in an elite biomedical specialty, while \citet{moed2013studying} and \citet{moed2014bibliometric} demonstrated how Scopus author profiles can be used to track international migration at scale, while also highlighting their error rates and interpretive limitations. \citet{robinson2019many} proposed a typology distinguishing migrants, who change their country of affiliation, from travelers, who add affiliations abroad, and found that travelers constitute the majority of mobile scholars, whereas migrants tend to have higher research impact. Subsequent studies have related researcher mobility to academic performance, reporting higher citation impact among mobile researchers~\cite{sugimoto2017scientists,petersen2018multiscale}, although these associations vary with the geographical scale of mobility~\cite{halevi2016researchers}, institutional rank~\cite{deville2014career}, and researchers' collaboration patterns and network positions~\cite{kato2017national,momeni2022many}. Recent work further shows that international researcher mobility strengthens collaboration with researchers in host countries but has limited effects on citation flows~\cite{wu2026persistent}. Other studies have examined mobility within specific national and regional contexts, including return migration among German-affiliated researchers~\cite{zhao2022return}, brain drain and gain in Russia~\cite{subbotin2021brain}, and scientific mobility in the Middle East and North Africa~\cite{el2021analyzing}. Collectively, these studies establish important methodological foundations for measuring researcher mobility, but much of the evidence remains focused on specific populations, individual outcomes, or geographically bounded settings.

A second body of work examines the global geography of scientific mobility and its determinants. Using Scopus affiliation changes over 1970--2014, \citet{czaika2018globalisation} documented increasingly diverse origins and destinations and an eastward shift in the centre of gravity of scientific mobility. Similarly, \citet{yenilmez2026fifty} showed that the global migration network became denser and less concentrated between 1974 and 2023, with the share of the United States declining as China, India, and South Korea gained prominence. Studies covering shorter observation periods have estimated annual migration flows across countries~\cite{sanliturk2023global,akbaritabar2026bilateral}, identified major destinations among highly mobile scholars~\cite{aref2019demography}, and shown that global cities attract and retain prolific scientists~\cite{verginer2021talent}. Research on the determinants of mobility has associated international flows with R\&D resources and visa restrictions~\cite{appelt2015factors,czaika2018globalisation}, economic development~\cite{sanliturk2023global}, and national scientific capacity~\cite{chinchilla2018global}. Other studies have examined specific policy and geopolitical episodes, including the consequences of the Brexit referendum~\cite{sanliturk2024homecoming}. Building on these studies, our work brings together three complementary dimensions: individual career trajectories and post-migration outcomes following researchers' first international moves; the association between regional R\&D expenditure and the geographical distribution of internationally mobile researchers; and the correspondence between major policy and geopolitical developments and long-term shifts in scientific mobility.

%% file: Dataset/Dataset.tex
\section{Dataset and Methodology}
This section describes the data construction and analytical procedures used to examine international researcher mobility. We first construct longitudinal researcher profiles from publication records and define countries of origin and regional groupings. We then identify international migration events, classify researchers according to their mobility status, and derive measures of researcher migration. Finally, we describe the research and development (R\&D) expenditure data used to examine the relationship between research capacity and researcher mobility.

\subsection{Data Collection}
To reconstruct longitudinal researcher profiles, we extracted scholarly works from the OpenAlex API~\cite{priem2022openalex} in January 2026. We collected all scholarly works published through the end of 2025. For each work, OpenAlex provides the publication year, author identifiers, institutional affiliations and their countries, research domains, and citation counts. Each author and work has a unique OpenAlex identifier, allowing publications to be linked across a researcher's career. We excluded publications without author affiliation information because an affiliation is required to place a researcher in a country in a given year. 

\subsection{Author Profiles}
For each author, we constructed a year-by-year sequence of affiliation countries from their publication records.
When an author reported affiliations in multiple countries within the same year, we assigned the most frequently reported affiliation country for that year. Because researchers do not publish every year, we assigned each non-publishing year the country affiliation recorded in the most recent preceding publication year, following~\citet{akbaritabar2026bilateral}. This procedure provides continuous annual trajectories while carrying forward the last observed country affiliation.
As we mentioned, many scholars do not publish every year, the migration data suffer from left- and right-censoring, as a researcher's career may begin before or continue beyond the observation period~\cite{ghorbanpour2025differentiating}. To mitigate these limitations and capture substantial portions of researchers' publishing careers, we retained authors whose first publication appeared between 1970 and 2016 and whose publishing career, measured from the first to the last publication year, spanned at least ten years. The resulting dataset comprises of $4.54M$ (4,546,542) authors. These profiles form the basis for assigning countries and regions, identifying migration events, and classifying researchers by mobility status.

\subsection{Country of Origin and Regions}\label{sec:origin}
Bibliometric data do not record nationality or citizenship. Following prior bibliometric mobility studies~\cite{scellato2012mobile,sugimoto2017scientists}, we define a researcher's country of origin as the affiliation country of their first publication. This represents academic origin rather than nationality. Researchers whose academic careers began outside their country of birth or prior residence are assigned the country of their first publication affiliation. Consequently, this proxy may misclassify some researchers' migration status~\cite{ghorbanpour2025differentiating}. Using this definition, we assigned researchers to 228 countries.

We grouped countries into twelve world regions, adapting the United Nations M49 geoscheme~\cite{UNSD_M49} and the regional groupings used in previous bibliometric studies~\cite{gomez2026growing,sugimoto2017scientists}. Following \citet{gomez2026growing}, who treats the United States and China as separate units because of their distinct status in global science, we treated the United States, the United Kingdom, China, and the European Union as separate regions, reflecting their positions as prominent hubs in international researcher mobility~\cite{sugimoto2017scientists}. Table~\ref{tab:country_region_mapping} lists the country-to-region mapping and their region abbreviations.

\begin{table*}[htbp]
\centering
\small
\begin{tabular}{p{2.5cm}p{1.0cm}p{10cm}}
\hline
\textbf{Region} & \textbf{Abbr.} & \textbf{Countries} \\
\hline
United States & USA & United States \\
\hline
China & CN & China \\
\hline
United Kingdom & UK & England, Scotland, Wales, Northern Ireland\\
\hline
European Union & EU &
Austria, Belgium, Bulgaria, Croatia, Cyprus, Czech Republic, Denmark, Estonia,
Finland, France, Germany, Greece, Hungary, Ireland, Italy, Latvia, Lithuania,
Luxembourg, Malta, Netherlands, Poland, Portugal, Romania, Slovakia, Slovenia,
Spain, Sweden \\
\hline
Non-EU Europe & NEU &
Albania, Andorra, Armenia, Azerbaijan, Belarus, Bosnia and Herzegovina,
Faroe Islands, Georgia, Gibraltar, Iceland, Isle of Man, Jersey, Liechtenstein,
Moldova, Monaco, Montenegro, North Macedonia, Norway, Russia, San Marino,
Serbia, Svalbard and Jan Mayen, Switzerland, Ukraine, Vatican City, Kosovo \\
\hline
East \& South-East Asia & ESEA &
Brunei, Cambodia, China Hong Kong SAR, China Macao SAR, Fiji, Indonesia,
Japan, Kazakhstan, Kyrgyzstan, Laos, Malaysia, Mongolia, Myanmar,
North Korea, Philippines, Singapore, South Korea, Taiwan, Tajikistan,
Thailand, Timor-Leste, Turkmenistan, Uzbekistan, Vietnam \\
\hline
South Asia & SAS &
Afghanistan, Bangladesh, Bhutan, India, Maldives, Nepal, Pakistan,
Sri Lanka \\
\hline
Middle East & ME &
Bahrain, Iran, Iraq, Israel, Jordan, Kuwait, Lebanon, Oman, Palestine,
Qatar, Saudi Arabia, Syria, Turkey, United Arab Emirates, Yemen \\
\hline
North America (except USA) & NA &
Anguilla, Antigua and Barbuda, Aruba, Bahamas, Barbados, Belize, Bermuda,
British Virgin Islands, Canada, Cayman Islands, Costa Rica, Cuba, Curaçao,
Dominica, Dominican Republic, El Salvador, Greenland, Grenada, Guadeloupe,
Guatemala, Haiti, Honduras, Jamaica, Martinique, Mexico, Montserrat,
Nicaragua, Panama, Puerto Rico, Saint Kitts and Nevis, Saint Lucia,
Saint Vincent and the Grenadines, Sint Maarten, Trinidad and Tobago,
Turks and Caicos Islands, U.S. Virgin Islands \\
\hline
South America & SA &
Argentina, Bolivia, Brazil, Chile, Colombia, Ecuador, Falkland Islands,
French Guiana, Guyana, Paraguay, Peru, Suriname, Uruguay, Venezuela \\
\hline
Oceania & OC &
American Samoa, Australia, Cook Islands, Fiji, French Polynesia, Guam,
Kiribati, Marshall Islands, Micronesia, Nauru, New Caledonia, New Zealand,
Niue, Northern Mariana Islands, Palau, Papua New Guinea, Samoa,
Solomon Islands, Tonga, Tuvalu, Vanuatu, Wallis and Futuna \\
\hline
Africa & AF &
Algeria, Angola, Benin, Botswana, Burkina Faso, Burundi, Cameroon,
Cape Verde, Central African Republic, Chad, Comoros, Democratic Republic
of the Congo, Djibouti, Egypt, Equatorial Guinea, Eritrea, Eswatini,
Ethiopia, Gabon, Gambia, Ghana, Guinea, Guinea-Bissau, Ivory Coast,
Kenya, Lesotho, Liberia, Libya, Madagascar, Malawi, Mali, Mauritania,
Mauritius, Morocco, Mozambique, Namibia, Niger, Nigeria, Republic of the Congo,
Rwanda, São Tomé and Príncipe, Senegal, Seychelles, Sierra Leone, Somalia,
South Africa, South Sudan, Sudan, Tanzania, Togo, Tunisia, Uganda,
Zambia, Zimbabwe, Réunion \\
\hline
\end{tabular}
\caption{Country-to-region mapping used in the analysis.}
\label{tab:country_region_mapping}
\end{table*}

%% file: Method/Method.tex
\subsection{Identifying Migration Events}
The United Nations defines international migration as a change in the country of usual residence lasting at least one year~\cite{united1995department,united2011statistics}. Following this definition, we consider a change in a researcher's affiliation country that persists for at least one year as an international migration event.

Migration events were identified by comparing each researcher's affiliation country across consecutive years, following previous bibliometric studies~\cite{laudel2003studying,scellato2012mobile,robinson2019many}. Detection was performed after backfilling non-publishing years to avoid incorrectly identifying gaps in publication activity as migration events. 
The resulting events were used to classify researchers by mobility status and to compute aggregate mobility indicators, including net migration rates and regional inflow shares.

\subsection{Mobility Classification}\label{sec:mobility_classification}
Building on previous bibliometric studies that distinguish between mobile and non-mobile researchers~\cite{scellato2012mobile}, we extend this binary classification by separating permanent emigration from return migration. Accordingly, we classified each researcher into one of three mutually exclusive groups:

\begin{enumerate}
    \item \textbf{Non-mobile:} Researchers whose entire publication record is associated with a single country, indicating no evidence of international mobility~\cite{wei2026academics}.

    \item \textbf{Emigrants:} 
    Researchers with at least one international migration event whose most recent affiliation is in a country other than their country of origin. Because careers are observed only up to 2025, researchers whose latest recorded affiliation remains abroad at the end of the observation period.

    \item \textbf{Returnees}: Researchers with at least one international migration event whose most recent affiliation is in their country of origin, indicating a return following a period abroad. Return migration provides an observable indicator of brain circulation, as returning researchers may bring back human capital and international ties acquired abroad~\cite{zweig2006competing}. 
\end{enumerate}

This classification enables separate analyses of brain drain and brain circulation, as well as comparisons of career outcomes across the three mobility groups.

\subsection{Migration Measures}
We aggregated migration events by destination and source world region and year. Each international migration event was counted as one move, including moves between countries within the same region (e.g., between EU member states). Thus, the aggregation captures cross-country mobility rather than only movements between regions.

To quantify the attractiveness of a destination, we computed the annual \emph{inflow share} of region $r$ in year $t$, defined as the proportion of all international moves directed to that region:
\begin{equation}
\mathrm{InflowShare}_{r,t} =
\frac{I_{r,t}}{\sum_{k \in \mathcal{R}} I_{k,t}},
\end{equation}
where $I_{r,t}$ denotes the number of migration events arriving in region $r$ in year $t$, and $\mathcal{R}$ is the set of destination regions.

To characterize the geographical composition of arrivals, we computed the \emph{source-region share of inflows}. For each destination region $d$, this measure represents the proportion of incoming researchers originating from source region $s$:
\begin{equation}
\mathrm{SourceShare}_{s,d,t} =
\frac{M_{s,d,t}}{\sum_{k \in \mathcal{R}} M_{k,d,t}},
\end{equation}
where $M_{s,d,t}$ denotes the number of migration events from source region $s$ to destination region $d$ in year $t$.

To examine longer-term migration outcomes, we further analyzed the outcomes of researchers' first international moves. This analysis was restricted to first migration events occurring on or before 2020, ensuring a minimum observation window of five years before the end of the dataset in 2025. Each first move was assigned to one of three outcomes: \textit{retained}, where the researcher remained in the first destination; \textit{return migration}, where the researcher subsequently returned to their country of origin; or \textit{onward migration}, where the researcher moved from the first destination to a third country.

\subsection{Research and Development Expenditure}
\label{sec:rd}
As a measure of research capacity, we used gross domestic expenditure on R\&D as a percentage of GDP from the World Bank~\cite{worldbank_rd}, which compiles data from the UNESCO Institute for Statistics. We considered only country-level observations, excluding the regional aggregates reported in the dataset, to ensure consistency with our own regional aggregation procedure.

Because the data series is sparse, we calculated the cumulative mean R\&D expenditure for each country $c$ at two reference years, 2000 and 2020, using all available observations up to and including the respective year:
\begin{equation}
\overline{\mathrm{RD}}_{c,y} =
\frac{1}{N_{c,y}}
\sum_{\tau \leq y} \mathrm{RD}_{c,\tau},
\end{equation}
where $\mathrm{RD}_{c,\tau}$ denotes the observed R\&D expenditure in year $\tau$, and $N_{c,y}$ is the number of available observations up to and including reference year $y \in \{2000, 2020\}$.

We then aggregated these country-level estimates across the twelve world regions used in our mobility analysis by taking the arithmetic mean of countries with available observations:
\begin{equation}
\overline{\mathrm{RD}}_{r,y} =
\frac{1}{N_{r,y}}
\sum_{c \in r} \overline{\mathrm{RD}}_{c,y},
\end{equation}
where $N_{r,y}$ denotes the number of countries contributing to the regional estimate. Countries with no observations up to reference year $y$ were excluded.

\subsection{Research Performance Measures}
\label{sec:performance}

To compare research performance across the three mobility groups, we computed six career-level indicators from each researcher's publication record. \emph{Career span} is the number of years between the first and last publication. \emph{Publication rate} is the total number of publications divided by career span, while \emph{citation rate} is the total citations received by these publications divided by career span. The \emph{h-index} is the largest number $h$ such that a researcher has at least $h$ publications, each with at least $h$ citations~\cite{hirsch2005index}. The \emph{i10-index} is the number of publications with at least ten citations. Finally, \emph{mean team size} is the average number of authors per publication.

%% file: Result/Result.tex
\section{Results}
This section presents the results in the order of our research questions. We first establish the basis for the analysis by describing the distribution of researchers across the three mobility classes by region of origin and by confirming that the classification reproduces known performance differences between mobile and non-mobile researchers. We address RQ1 by examining whether first international destinations retain the researchers they receive. We then address RQ2 by examining how the global destination structure has evolved over time. Finally, we address RQ3 by relating regional shares of mobile researchers to R\&D expenditure, and RQ4 by examining whether shifts in mobility coincide with four major policy and geopolitical events.

\subsection{Mobility Classes and Research Performance}\label{sec:res_distribution}
\begin{figure*}[t]
    \centering
    \begin{subfigure}[b]{0.25\columnwidth}
        \centering
        \includegraphics[width=\linewidth,keepaspectratio]{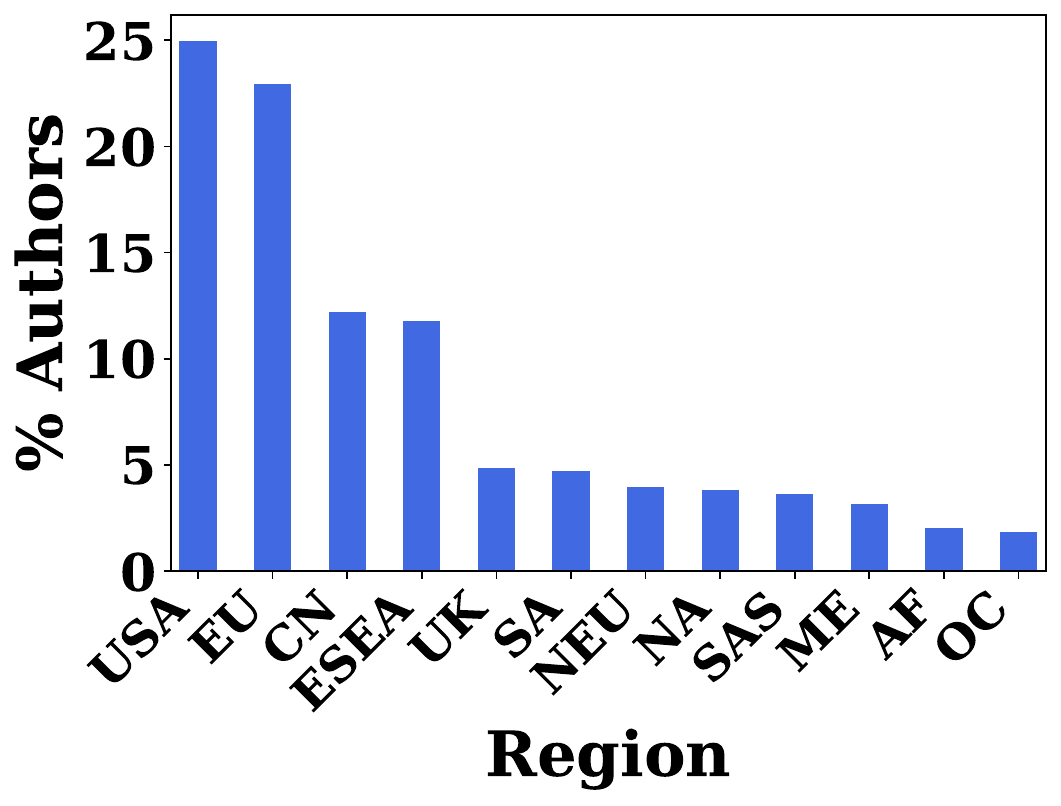}
        \caption{}
        \label{fig:origin_distribution}
    \end{subfigure}
    \hfill
    \begin{subfigure}[b]{0.4\columnwidth}
        \centering
        \includegraphics[width=\linewidth,keepaspectratio]{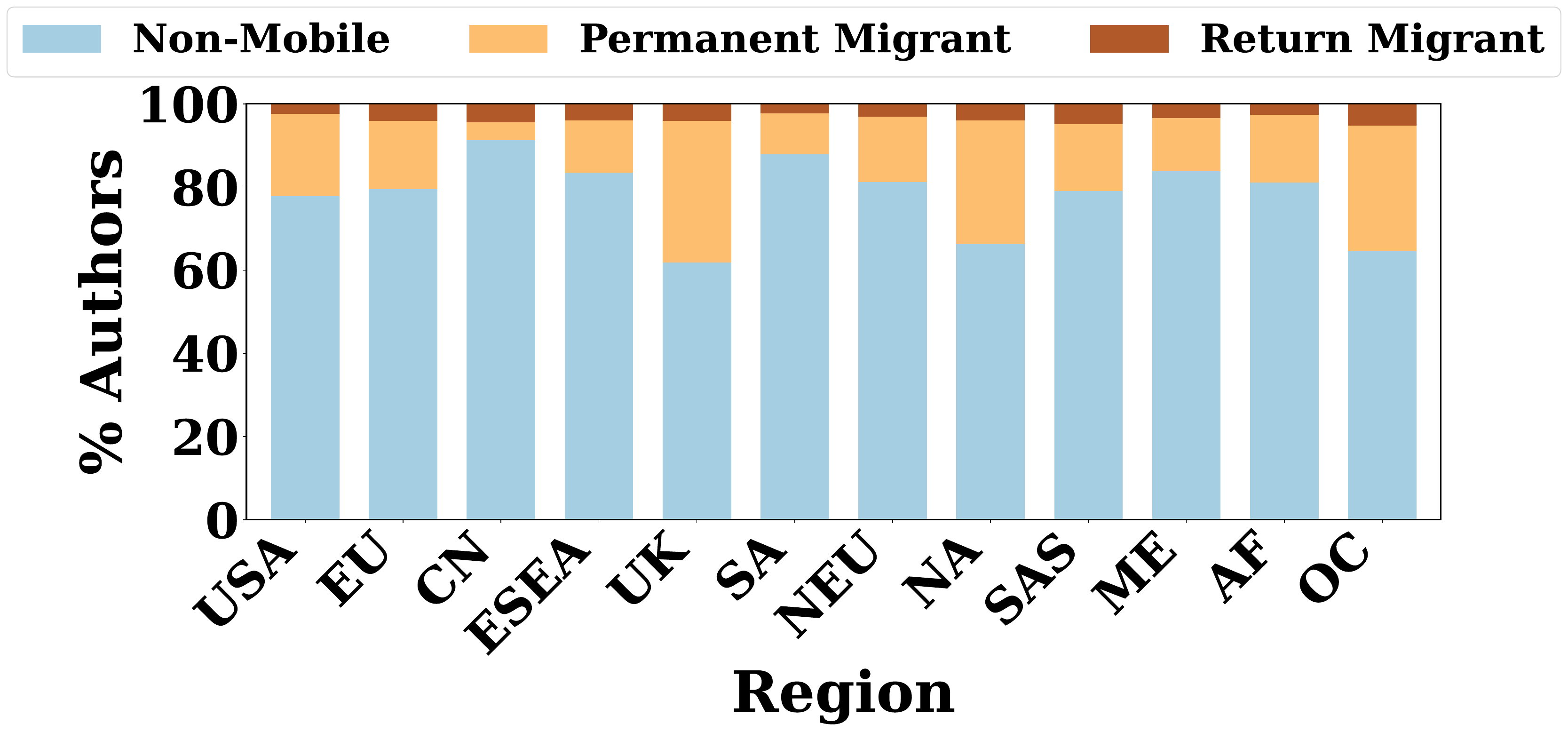}
        \caption{}
        \label{fig:mobility_distribution}
    \end{subfigure}
    \hfill
    \begin{subfigure}{0.32\columnwidth}
        \centering
        \includegraphics[width=\linewidth,keepaspectratio]{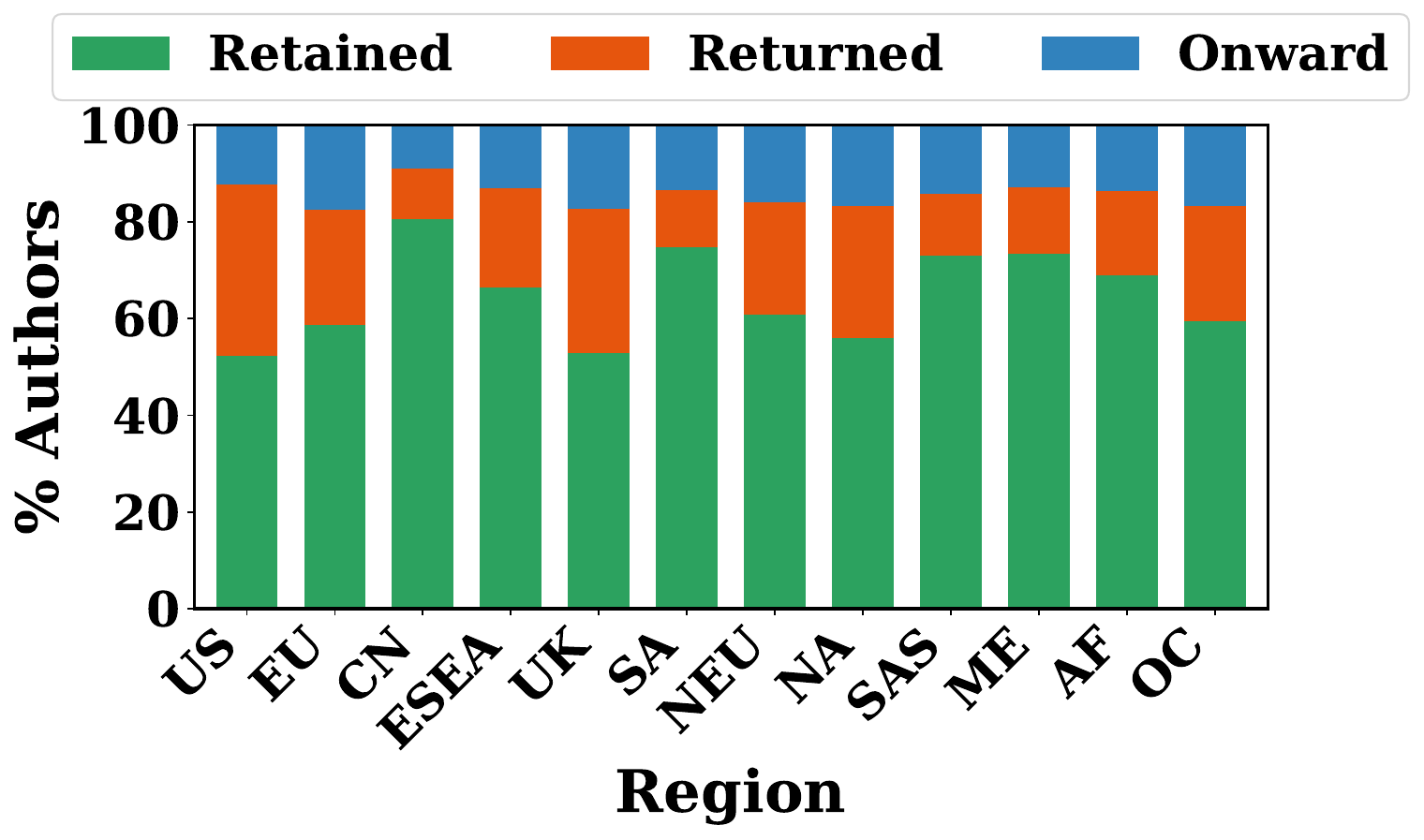}
        \caption{}
        \label{fig:first_move}
    \end{subfigure}

    \caption{
    (a) Distribution of researchers by origin region. 
    (b) Distribution of researchers by mobility type across origin regions. 
    (c) Post-mobility outcomes by first-move destination region. Retention in the destination, return migration to the origin, and onward migration. China exhibits the highest retention and the lowest onward-migration rate among first-move destinations.
    }
    \label{fig:regional_distribution}
\end{figure*}

We first examine the geographic distribution of researchers by region of origin, defined by the country of affiliation in their first publication (Section~\ref{sec:origin}).
The global scientific workforce is geographically concentrated. Figure~\ref{fig:regional_distribution}a shows that the United States accounts for 24.9\% of all researchers, followed by the European Union (23\%), China (12.2\%), and East \& Southeast Asia (11.8\%). Together, these four regions account for nearly 72\% of all researchers.

\textbf{Overall mobility distribution.} 
To examine the extent of international mobility, 
we classified researchers in three mobility class as defined in Section~\ref{sec:mobility_classification}. We find that most researchers 79.9\% are classified as \textit{non-mobile}, having pursued their research careers in their country of origin without sustained international relocation. The remaining researchers are classified as \textit{emigrants} (16.5\%), who have established their careers abroad and remained outside their country of origin, or \textit{returnees} (3.6\%), who eventually returned to their country of origin after international move. The share of mobile researchers (20.1\%) is considerably higher than the 3.7\% reported by \citet{robinson2019many} for authors publishing in 2008--2015. Two differences contribute to this gap. First, a shorter observation window may miss international moves that occur before or after it. Second, \citet{robinson2019many} include all authors with at least one publication within the observation window, whereas our sample is restricted to researchers with career spans of at least 10 years, thereby providing greater opportunity for international mobility.

\textbf{Regional variation in mobility.} Figure~\ref{fig:regional_distribution}b shows that mobility patterns differ markedly by regions of origin. Researchers originating from China exhibit the highest retention, with 91.3\% remaining in their country of origin throughout their observed careers, followed by researchers from South America (SA) (87.9\%) and the Middle East (ME) (83.8\%). In contrast, researchers originating from the United Kingdom (UK) have the highest share of emigrants (34.0\%), followed by those from Oceania(OC) (30.2\%) and North America (NA) (29.7\%). The USA also has a relatively high share of emigrants (19.9\%), whereas China has the lowest (4.3\%).
Return migration accounts for less than 6\% of researchers in every origin region. The highest shares of returnees are observed among researchers from OC (5.2\%), SAS (4.9\%), China (4.4\%), the EU (4.1\%), and the UK (4.1\%). The corresponding shares are lowest for SA (2.2\%), the USA (2.4\%), and AF (2.6\%).

These results reveal substantial regional heterogeneity in researcher mobility. Although most researchers remain in their country of origin, the likelihood of a sustained career abroad differs considerably across regions. Researchers from China exhibit particularly high domestic retention, whereas those from the UK, OC, and NA are more likely to settle abroad. Across all origin regions, emigrants are more common than returnees.

\input{Result/Performance}

\subsection{Mobility after First-move}
To address RQ1, we track mobile researchers from their first international destination to determine whether they remain there, return to their country of origin, or move on to a third country.
The analysis is restricted to first moves made in or before 2020, so that each move is observed for at least five years.

For most mobile researchers, the first destination becomes a long-term academic home. Specifically, 61.98\% of mobile researchers remain there, 23.88\% return to their country of origin, and 14.14\% move on to a third country. 

Figure~\ref{fig:regional_distribution}c shows that retention varies substantially across destination regions.
China retains the largest share of the researchers it receives: 80.63\% remain after their first international move, 10.46\% return to their country of origin, and 8.91\% move on. SA (74.68\%), ME (73.35\%), and SAS (72.97\%) also show high retention, with fewer than 15\% moving on. In contrast, the USA and the UK retain only about half of the researchers they receive (52.26\% and 52.87\%, respectively) and have the highest return rates (35.39\% and 29.78\%, respectively). European destinations occupy an intermediate position, with retention rates of 58.66\% in the EU and 60.83\% in NEU, accompanied by moderate levels of return and onward migration.

These patterns reveal substantial differences across destination regions in researchers' post-arrival trajectories. While some regions retain a large proportion of incoming researchers, others, notably the USA and the UK, have higher shares of researchers subsequently returning to their countries of origin. Retention therefore captures a distinct dimension of destination-level mobility. 

\input{Result/Move}
\input{Result/R_D_Impact}
\input{Result/Policy}

%% file: Result/Performance.tex
\textbf{Research performance across mobility classes.}
To examine the impact of mobility on research performance,
we compared research performance across the three mobility classes. Research performance is measured on six career indicators: career span, publication rate, citation rate per year, h-index, i10-index, and mean team size.
Table~\ref{mobility_performance} shows that the ordering is consistent across all six indicators. Return migrants have the highest values, followed by emigrants and non-mobile researchers. This pattern is consistent with prior evidence that internationally mobile researchers tend to have higher publication and citation performance than their non-mobile peers~\cite{sugimoto2017scientists,robinson2019many}. 

\begin{table}[t]
\centering
\footnotesize
\setlength{\tabcolsep}{3pt}
\renewcommand{\arraystretch}{1.4}
\begin{tabular}{lcccccc}
\toprule
\textbf{Mobility Class} &
\textbf{Career Span} &
\textbf{Pub. Rate} &
\textbf{Citations/Year} &
\textbf{h-index} &
\textbf{i10-index} &
\textbf{Team size} \\

\midrule
Non-Mobile        & 18.32 & 0.90 & 45.90  & 9.74  & 14.50 & 7.37 \\
Emigrant & 22.10 & 1.14 & 68.20  & 13.93 & 22.67 & 10.07 \\
Return Migrant    & 23.47 & 1.67 & 111.31 & 20.72 & 36.48 & 15.24 \\
\bottomrule
\end{tabular}
\caption{Research performance by mobility class (class means).}
\label{mobility_performance}
\end{table}

%% file: Result/Move.tex
\subsection{The Changing Geography of Researcher Mobility}
To address RQ2, we examine three complementary aspects of the changing destination structure: \textbf{a)} the breadth of destinations, measured by the effective number of destination regions; \textbf{b)} the concentration of inflows among leading destinations; and \textbf{c)} source--destination transitions, which identify the regional corridors underlying these changes. We consider international migration events observed through 2020 to maintain a consistent observation window.

\begin{figure}[t]
\centering
\begin{minipage}{0.45\columnwidth}
    \centering    \includegraphics[width=\linewidth,height=0.2\textheight, keepaspectratio=true]{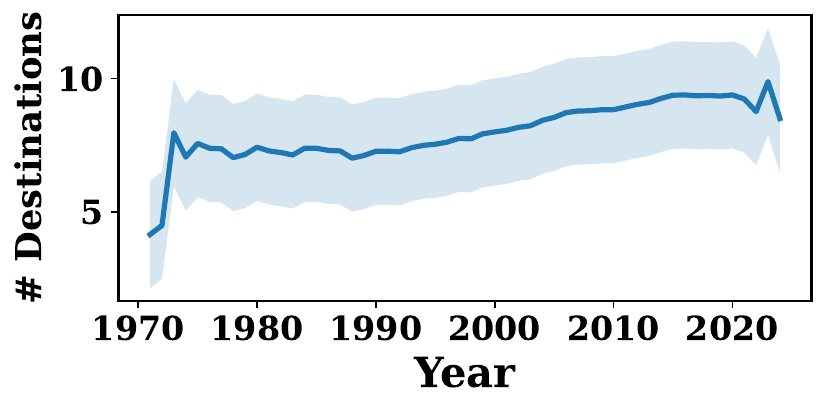}
    \\
    \small (a)
\end{minipage}
\hfill
\begin{minipage}{0.53\columnwidth}
    \centering    \includegraphics[width=\linewidth,height=0.2\textheight, keepaspectratio=true]{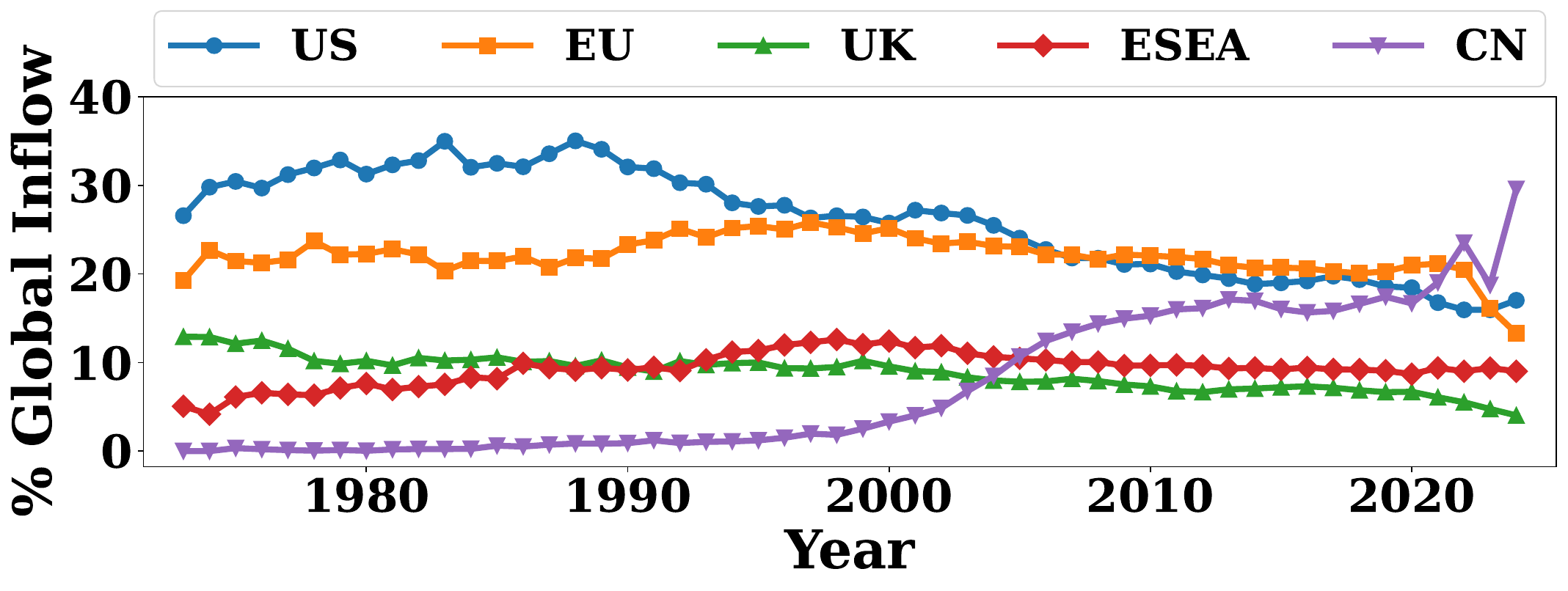}
    \\
    \small (b)
\end{minipage}

\caption{(a) Effective number of destination regions measured using exponentiated Shannon diversity of annual destination inflows. Over time, destinations become more diverse. (b) The proportion of global researcher inflows received by the two largest destination regions each year. Over time, concentration decreases.}
\label{fig:destination}
\end{figure}

\emph{\textbf{a) Destination Diversity.}} To examine whether international researcher movements are concentrated in a few destinations or distributed across a broader range of destinations, we track changes in the effective number of destination regions over time. We measured the effective number of destination regions, using the exponentiated Shannon entropy of annual inflows.
Figure~\ref{fig:destination}(a) shows three distinct phases of destination diversity. From 1974 to 1992, the effective number remained relatively stable, between 7.0 and 7.6. From 1993 onwards, it increased substantially, rising from 7.41 in 1993 to 9.37 in 2015. It crossed 8 in 2000 and 9 in 2012, then stabilized around 9.4 between 2016 and 2020. Thus, the effective number of destination regions increased, indicating a gradual diversification of international researcher destinations. This pattern is consistent with earlier evidence of the decentralization of scientific mobility~\cite{czaika2018globalisation,yenilmez2026fifty}.

\emph{\textbf{b) Destination Concentration.}} To identify which destinations gained or lost prominence during this diversification, we examine the annual share of global inflows received by the five leading destination region. Figure~\ref{fig:destination}b shows a substantial reordering of the leading destinations. 
In the 1970s and 1990s, the USA alone attracted 30--35\% of all international moves. But its share began declining in the early 1990s, falling to 25.8\% in 2000 and 18.5\% in 2020. In contrast, the EU maintained a relatively stable share of approximately 20--26\% throughout the study period, overtaking the USA as the largest destination in 2009. The most significant change was the rise of China. Its share remained below 1\% until 1990, but increased rapidly thereafter, from 3.3\% in 2000 to 14.4\% in 2008, overtaking the UK in 2004 and ESEA in 2005. By 2020, China accounted for 16.7\% of global inflows, becoming the third-largest destination, with a share approaching that of the USA. In contrast, the UK, another established destination, declined from approximately 13\% in the 1970s to 6.7\% in 2020. ESEA followed a different trajectory: its share increased from 4.2\% in 1974 to a peak of 12.6\% in 1998, before declining to 8.7\% by 2020. These changes indicate a shift away from the historical dominance of the USA towards a more balanced distribution among three leading destinations: the EU, the USA, and China.

\emph{\textbf{c) Source--destination transitions.}} 
To determine whether the rise of new destinations is driven by a few corridors or reflects a broad shift, we compare regional mobility transition matrices for 2000 and 2020. Each row gives the conditional distribution of destinations for moves departing from a given source region, so that each cell represents the share of that region's outgoing moves directed to a particular destination.

\begin{figure}
    \centering
\includegraphics[width=\linewidth,height=0.3\textheight, keepaspectratio=true]{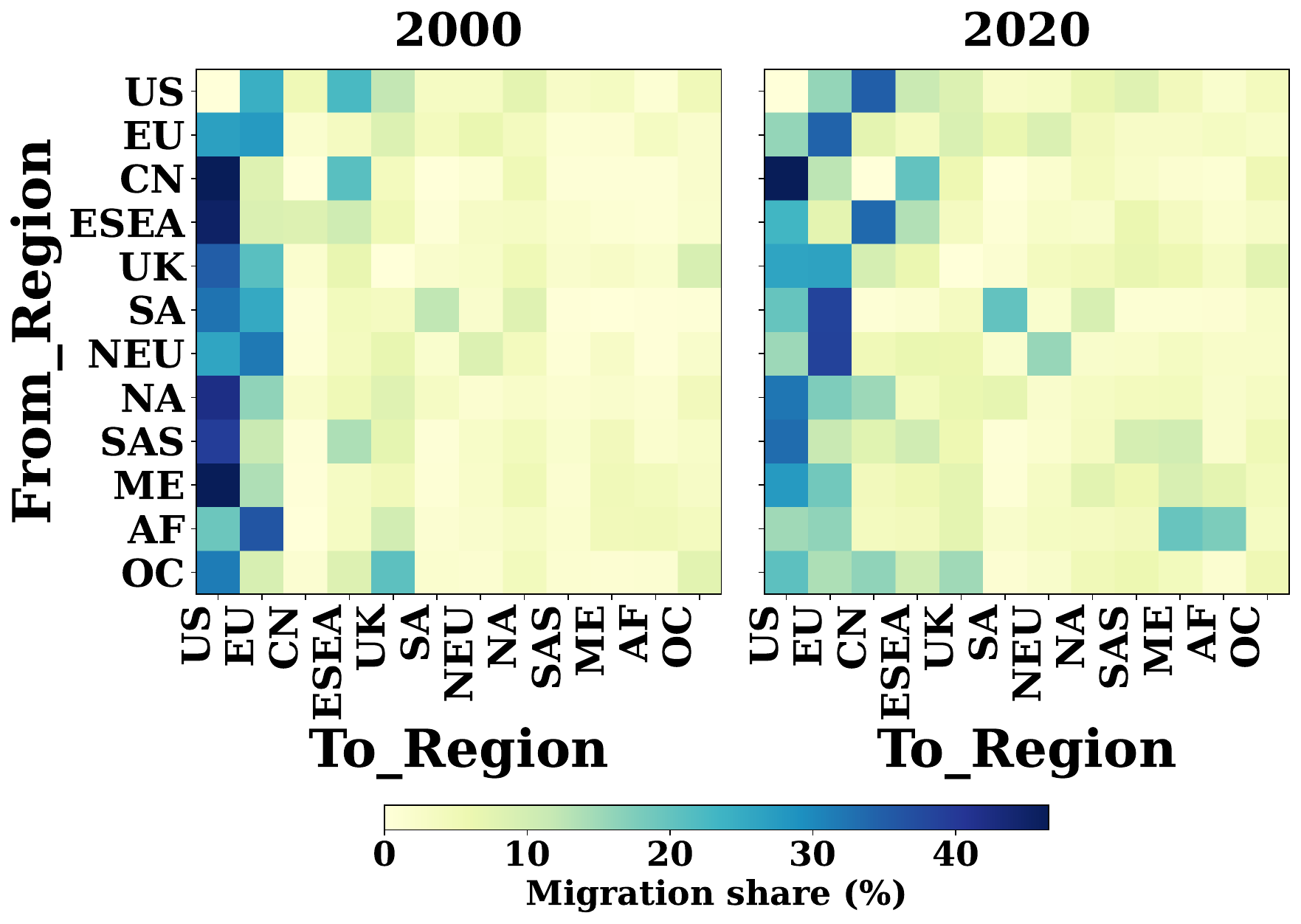}
   \caption{Regional mobility transition matrices in 2000 and 2020. Comparison of source–destination movement patterns shows a shift toward a more multipolar destination structure, with China emerging as a major destination across multiple source regions.}
    \label{fig:heatmap}
\end{figure}

Figure~\ref{fig:heatmap} shows that in 2000, international movements from most source regions were strongly concentrated toward the USA and the EU. Specifically, 52.5\% of movements originating from China and 50.9\% from East \& SE Asia were directed to the USA. The EU received approximately 28--41\% of moves from the EU, South America, non-EU Europe, and Africa. China, by contrast, attracted less than 10\% of moves from any region.

By 2020, the picture had changed substantially.
The USA lost share across all source regions, with its share roughly halving for several of them, including ESEA (50.9\% to 23.2\%) and the Middle East (52.5\% to 27.6\%). In contrast, China gained prominence across multiple corridors. The share of movements from ESEA directed to China increased from 9.3\% to 33.6\%, making China the leading destination for researchers from the region.
China's share increased from 5.6\% to 34.8\% for movements originating from the USA and from 2.5\% to 14.9\% for those from North America. The increase was even more pronounced for Oceania (1.3\% to 16.1\%) and the EU (1.7\% to 7.1\%). South America was the only source region from which China's share did not increase.
Notably, China also became the largest destination for movements originating from the USA. The EU followed a different trajectory, strengthening its position as a destination for movements originating from Europe and South America. Its share of movements from South America increased from 28.5\% to 38.4\%. A distinct regional redistribution was also evident for African researchers. The share of movements directed to the EU declined from 40.7\% to 16.1\%, while movements to the Middle East increased from 4.9\% to 19.6\% and those within Africa from 5.2\% to 17.7\%.

\textbf{Answer to RQ2.} The geography of scientific mobility has changed substantially. Since the early 1990s, moves have spread across more destinations, and the leading destinations have been reordered. The USA's share of global inflows declined, the EU became the largest destination, and China emerged as a major destination.
Whether these shifts are associated with research capacity and with major policy and geopolitical events is examined in Sections~\ref{sec:res_rd} and~\ref{sec:res_events}.

%% file: Result/R_D_Impact.tex
\subsection{R\&D Investment and Regional Attractiveness}\label{sec:res_rd}
Research investment is an important indicator of a region's scientific capacity and may shape its ability to attract internationally mobile researchers. We use gross domestic expenditure on R\&D as a percentage of GDP (R\&D intensity) as an indicator of research capacity. We compare regional R\&D intensity with the corresponding shares of global researcher inflows in 2000 and 2020. Regional R\&D intensity is calculated as described in Section~\ref{sec:rd}.

\begin{figure}[t]
\centering
\begin{minipage}{0.48\columnwidth}
    \centering    \includegraphics[width=\linewidth,height=0.2\textheight, keepaspectratio=true]{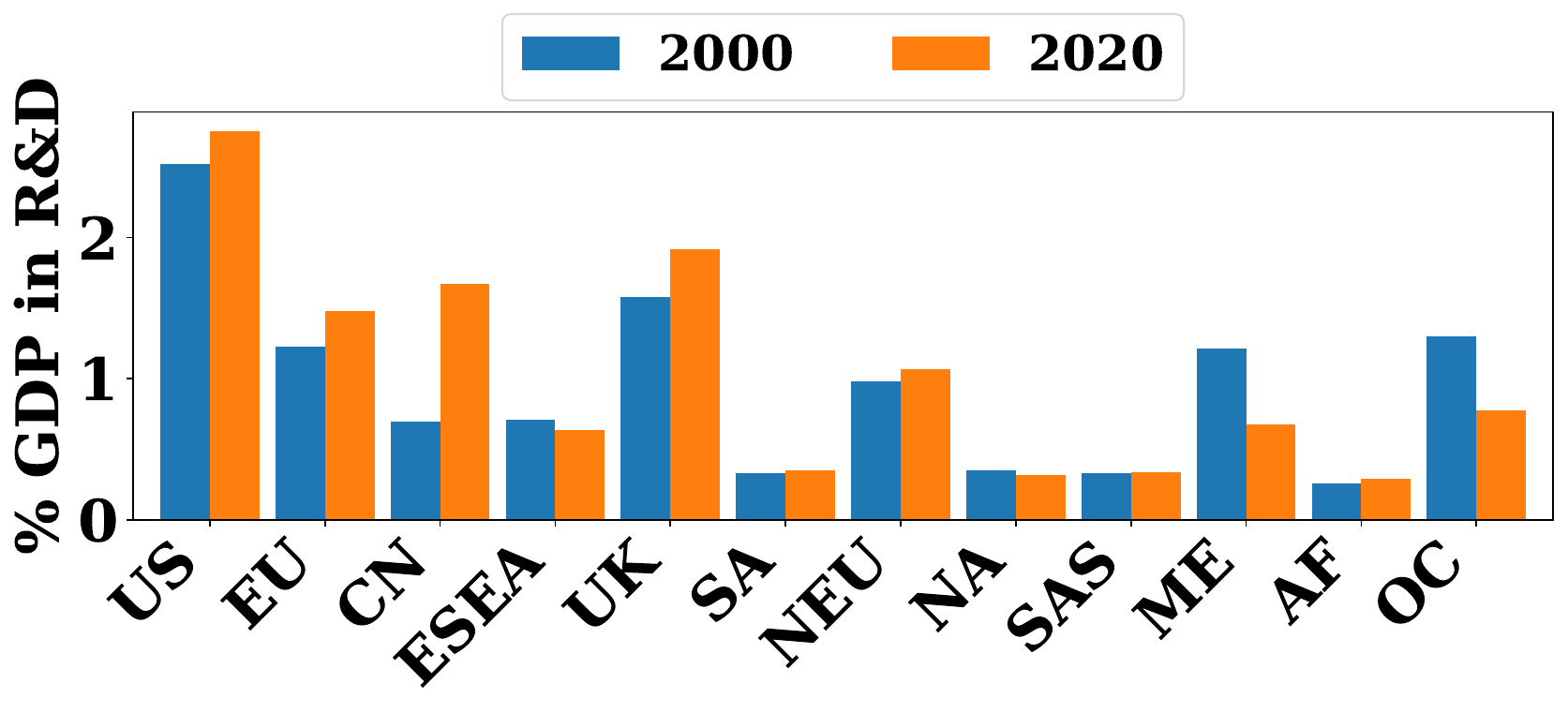}
    \\
    \small (a)
\end{minipage}
\hfill
\begin{minipage}{0.48\columnwidth}
    \centering    \includegraphics[width=\linewidth,height=0.2\textheight, keepaspectratio=true]{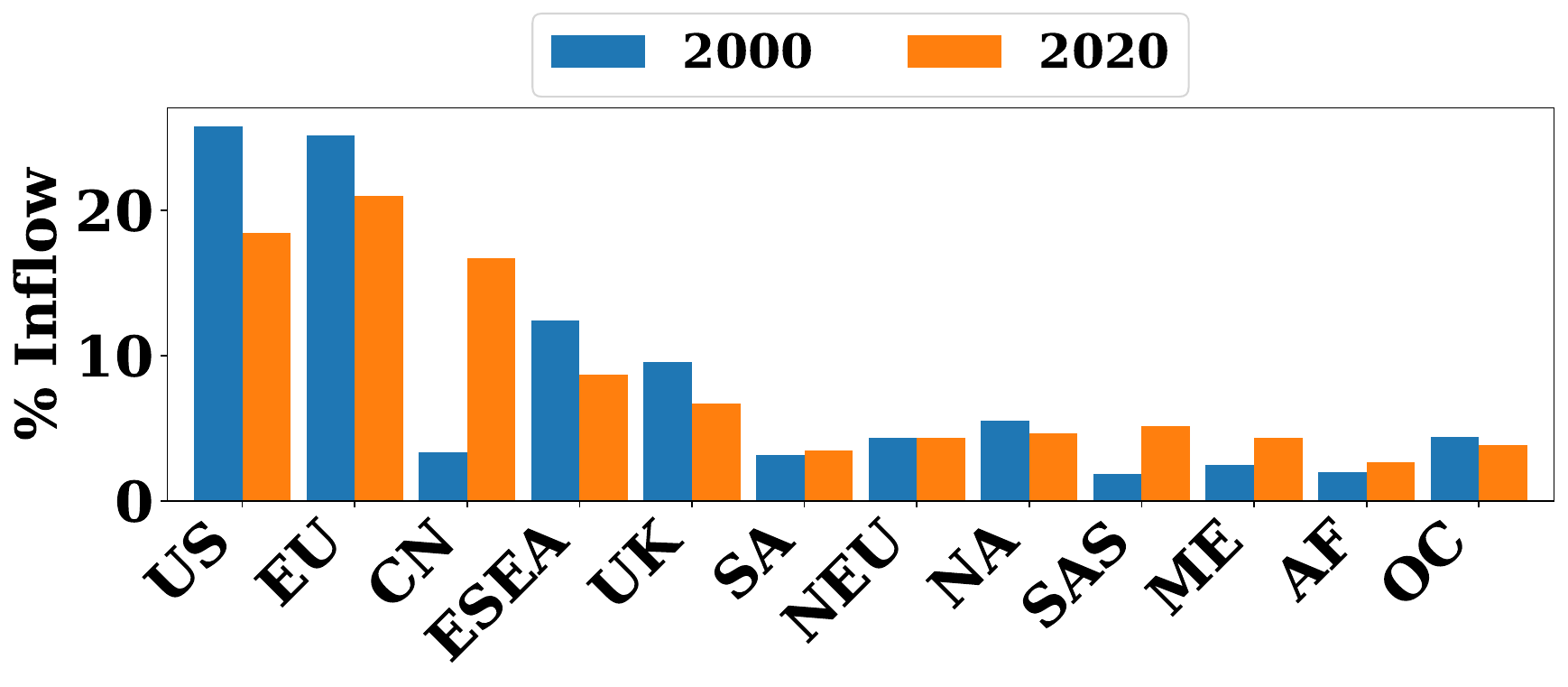}
    \\
    \small (b)
\end{minipage}

\caption{(a) Regional research and development (R\&D) expenditure as a percentage of GDP around 2000 and 2020. 
(b)Regional share of globally mobile researcher inflows in 2000 and 2020.}
\label{fig:rd_mobility}
\end{figure}

Figure~\ref{fig:rd_mobility} shows that research capacity is associated with a region's position among researcher destinations. Across the twelve regions, R\&D intensity and inflow share were positively correlated in both years (Spearman's $\rho=0.73$, $p=0.007$ in 2000; $\rho=0.65$, $p=0.022$ in 2020). The USA had the highest R\&D intensity in both periods, 2.52\% up to 2000 and 2.75\% up to 2020, followed by the UK at 1.58\% and 1.92\%, and the EU at 1.22\% and 1.48\%. These three regions were also among the four largest destinations in 2000.

However, changes in research investment did not correspond to changes in destination attractiveness. While the regional ranking of R\&D intensity changed relatively little, the distribution of researcher inflows shifted substantially. The combined share of the USA and the EU declined from 50.9\% to 39.4\%, while China rose from the eighth- to the third-largest destination. Across the twelve regions, changes in R\&D intensity were not significantly associated with changes in inflow share (Spearman's $\rho=-0.12$, $p=0.71$).

Regional trajectories further illustrate this divergence. China recorded the largest increase in average R\&D intensity, from 0.69\% to 1.67\%, alongside the largest gain in inflow share. South Asia, by contrast, increased its share of global inflows from 1.9\% to 5.2\% despite little change in R\&D intensity. Conversely, the USA, the UK, and the EU increased their R\&D intensity while their respective inflow shares declined by 7.3, 2.9, and 4.2 percentage points.

\textbf{Answer to RQ3.} Research capacity is associated with the relative attractiveness of destinations at a given time, but changes in R\&D investment alone do not account for shifts in the distribution of researcher inflows. This divergence points to other factors that may shape international researcher mobility. We therefore examine next whether major immigration policies and geopolitical events coincide with structural changes in researcher mobility.

%% file: Result/Policy.tex
\subsection{Policy and Geopolitical Events}\label{sec:res_events}
The changing geography of researcher mobility also raises the question of whether major policy and geopolitical developments coincide with shifts in international researcher flows. We examine four events that targeted or directly affected researcher mobility to or from specific countries: \textbf{a)} the dissolution of the Soviet Union and the 1992 Soviet Scientists Immigration Act; \textbf{b)} the temporary expansion and subsequent reversion of the United States H-1B cap (2000--2004); \textbf{c)} China's Thousand Talents Program (2008); and \textbf{d)} the tightening of H-1B adjudication from 2017. For each event, we analyze the flow most directly associated with it, identify structural breaks using the PELT change-point algorithm~\cite{killick2012optimal}.

\textbf{Soviet Union Dissolution(1991).} In December 1991, the Soviet Union dissolved, marking the end of the Soviet state and the emergence of independent republics. The dissolution resulted in 15 independent states: Russia, Ukraine, Belarus, Moldova, Armenia, Azerbaijan, Georgia, Kazakhstan, Kyrgyzstan, Tajikistan, Turkmenistan, Uzbekistan, Estonia, Latvia, and Lithuania.
In the following year, the USA enacted the Soviet Scientists Immigration Act of 1992,
to ease the immigration provisions for scientists and engineers from the former Soviet states. To examine whether these events coincided with changes in researcher flows to the USA, we measured the annual proportion of US-bound researchers from the fifteen former Soviet states during 1987--1997.

\begin{figure}[t]
\centering
\begin{minipage}{0.45\columnwidth}
    \centering \includegraphics[width=\linewidth,height=0.25\textheight, keepaspectratio=true]{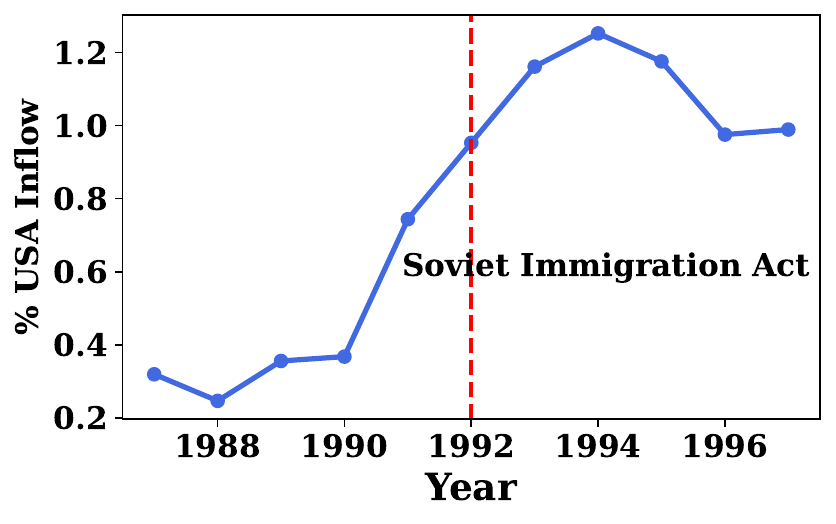}
    \\
    \small (a)
\end{minipage}
\hfill
\begin{minipage}{0.5\columnwidth}
    \centering
    \includegraphics[width=\linewidth,height=0.2\textheight, keepaspectratio=true]{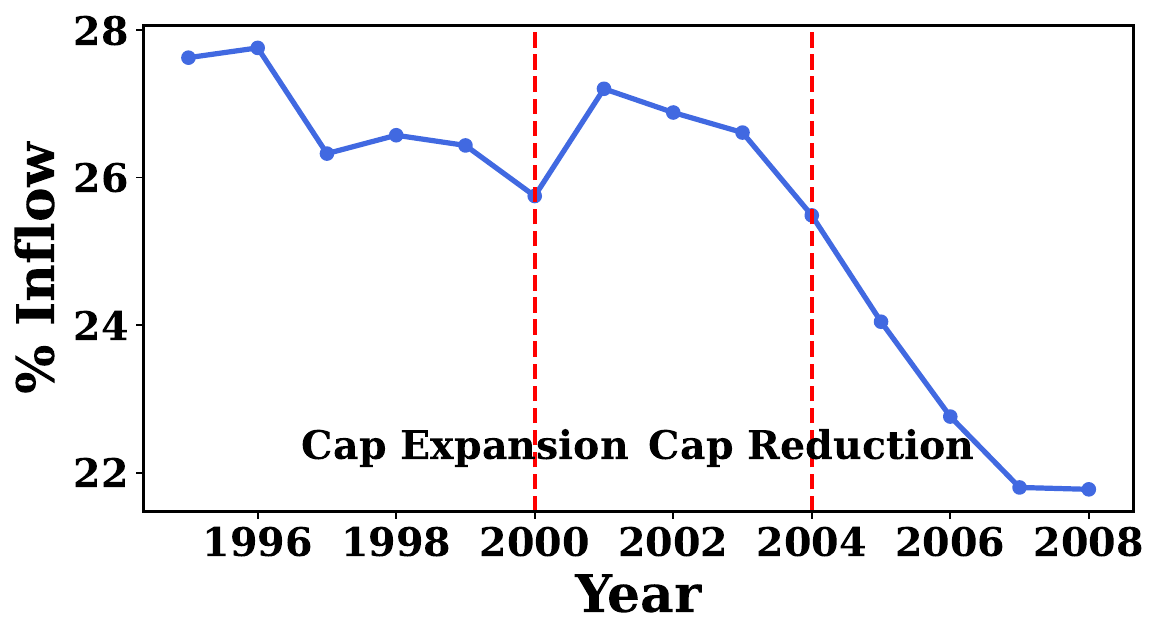}
    \\
    \small (b)
\end{minipage}

\caption{(a) Annual share of researchers from former Soviet Union countries among all researchers moving to the USA, 1987–1997. A change-point identified after 1991, coinciding with the collapse of the Soviet Union and the 1992 Soviet Scientists Immigration Act. (b)Annual share of globally mobile researchers moving to the USA, 1995–2008. Two breakpoints are identified: after 1999 and after 2004, coinciding with the temporary expansion of the H-1B visa cap and its reversion to the statutory level, respectively.  
}
\label{sov_h1b}
\end{figure}

Figure~\ref{sov_h1b} (a) shows the share increased sharply from 0.95\% in 1987 to 2.33\% in 1991, peaked at 4.47\% in 1994, and subsequently stabilized between approximately 3.5\% and 4.0\% through 1997. PELT identified a single structural breakpoint after 1991, corresponding to the transition between 1991 and 1992.
Based on this breakpoint, we compared the five years before (1987--1991) and the five years after (1993--1997). The average share of researchers from former Soviet countries increased from 1.24\% before the breakpoint to 3.97\% afterward. This difference was statistically significant (Welch's $t=-8.23$, $p<0.001$), with the Mann--Whitney U test yielding a consistent result ($U=0$, $p=0.0079$).

The increase was driven primarily by Russia. Movements originating from Russia accounted for 0.67--0.86\% of global movements during 1987--1990, rising to 2.48\% in 1993 and remaining at approximately 2.1\% through 1997. In contrast, movements from the other fourteen former Soviet states remained between 0.2\% and 0.4\% throughout the period. Overall, Russia accounted for 89\% of movements from the former Soviet states to the USA during 1987--1997.

Importantly, the increase in Russian outflows was not confined to the USA. Movements from Russia to the USA increased from 0.30\% of global movements in 1987 to 1.19\% in 1994. Flows to Germany also increased, from 0.05--0.11\% during 1987--1990 to 0.32\% in 1992, while movements to Israel rose from almost zero to 0.24\% in 1993. The increase in outflows to multiple destinations, together with the upward trend preceding 1992, suggests that the observed change was associated primarily with the broader geopolitical and institutional disruptions accompanying the dissolution of the Soviet Union. The 1992 Act may have further facilitated movements to the USA, but its contribution cannot be isolated from these concurrent developments.

\textbf{Expansion and reversion of the H-1B cap (2000--2004).}. In 2000, the USA temporarily raised the annual H-1B cap from 65,000 to 195,000 for fiscal years 2001--2003, before it reverted to 65,000 in 2004~\cite{AC21_2000, GAO2011H1B}. To examine whether this period coincided with changes in the USA's position as a destination for researchers, we analyzed its share of global researcher inflows during 1995--2008. PELT identified structural breaks after 1999 and 2003, corresponding to the introduction and expiration of the temporary cap expansion, respectively.

Figure~\ref{sov_h1b} (b) shows the USA's share of globally mobile researchers declined gradually from 27.63\% in 1995 to 26.44\% in 1999, with an average of 26.94\%. 
During the expansion period (2000--2003), it remained within a relatively narrow range (25.75--27.20\%), averaging 26.61\%. Following the reversion of the cap, the share declined from 25.49\% in 2004 to 21.78\% in 2008 (period mean: 23.18\%). A one-way ANOVA indicated significant differences among the three periods ($F=35.18$, $p<0.001$). 

During the expansion period, the composition of US-bound inflows shifted towards Asia. Compared with 1995--1999, the share of movements originating from ESEA increased from 12.9\% to 15.4\%, from China from 2.9\% to 4.9\%, and from South Asia from 3.5\% to 4.5\%. At the country level, increases were particularly evident for China, South Korea (0.9\% to 2.5\%), and India (3.3\% to 4.1\%), whereas the shares originating from the UK (16.7\% to 15.0\%) and the EU (30.5\% to 29.0\%) declined. These gains persisted after the cap reverted in 2004: all five countries with the largest gains during the expansion increased their shares further in 2004--2008. The same pattern was observed at the regional level, with the shares of ESEA, South Asia, and South America reaching 16.7\%, 5.3\%, and 3.0\%, respectively.

Despite the continued gains from these sources, the overall US share of global researcher inflows declined after 2004. This decline therefore did not reflect a reduction in the representation of these countries and regions within US-bound inflows. Rather, it coincided with the growing prominence of alternative destinations, particularly China, whose share of global inflows increased from 8.5\% to 14.4\% over the same period. 
These patterns indicate temporal associations with the cap expansion and reversion, rather than establishing their effects on aggregate researcher mobility.

\begin{figure}[t]
\centering
\begin{minipage}{0.48\columnwidth}
    \centering
    \includegraphics[width=\linewidth,height=0.2\textheight, keepaspectratio=true]{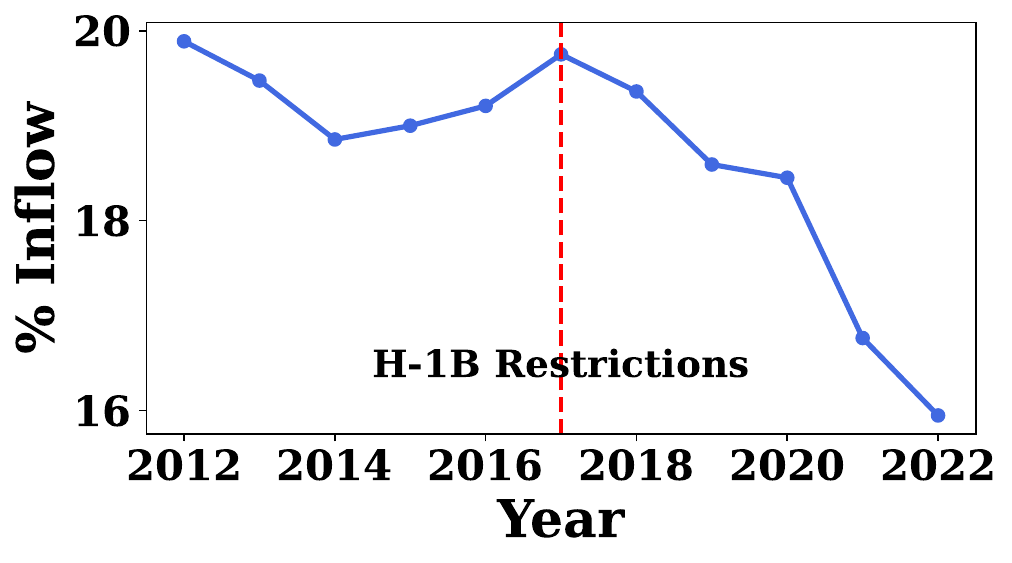}
    \\
    \small (a)
\end{minipage}
\hfill
\begin{minipage}{0.48\columnwidth}
    \centering
    \includegraphics[width=\linewidth,height=0.2\textheight, keepaspectratio=true]{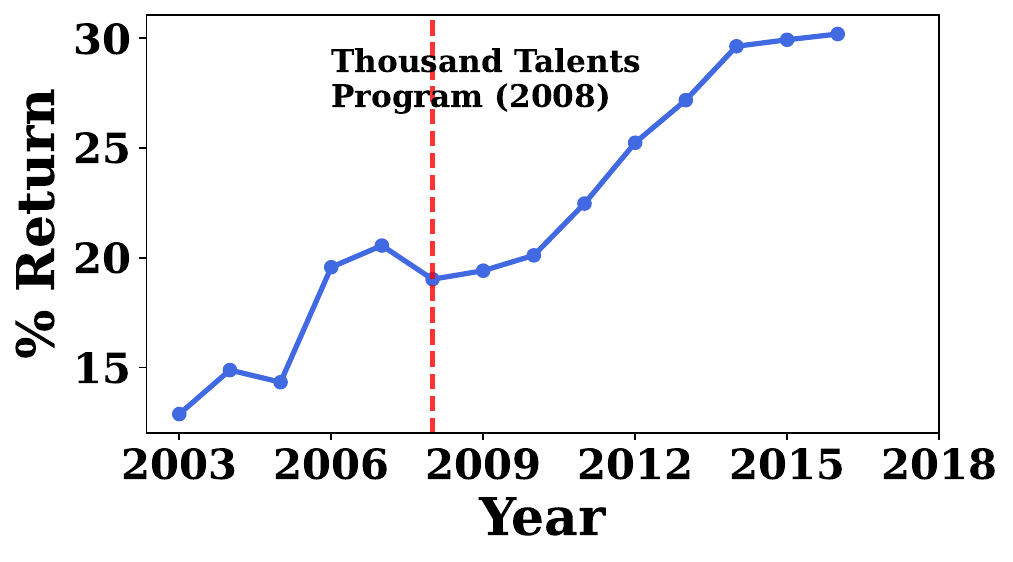}
    \\
    \small (b)
\end{minipage}

\caption{(a) Annual share of globally mobile researchers moving to the USA, 2012–2022. A single breakpoint is identified after 2016, coinciding with the introduction of administrative measures tightening H-1B adjudication. The share declined. (b) Annual return ratio of internationally mobile Chinese-origin researchers 2003–2016. Two breakpoints are identified, after 2007 and after 2012, bracketing the launch of the Thousand Talents Program in late 2008.}
\label{h1b_ttp}
\end{figure}

\textbf{H-1B Visa Restrictions (2017)}. Beginning in 2017, the United States introduced a series of administrative measures that increased scrutiny of H-1B visa petitions and tightened the adjudication process~\cite{Trump2017BAHA}. To examine whether they coincided with a change in the USA's attractiveness as a destination for researchers, we analyzed the US share of global researcher inflows during 2012--2022. 
PELT identified a single break after 2016. 
Figure~\ref{h1b_ttp} (a) shows that the United States attracted a relatively stable share of globally mobile researchers before the policy, averaging 19.29\% between 2012 and 2016. Following the introduction of the restrictions, the USA share remained comparable in 2017–2018 but subsequently declined steadily, falling from 19.36\% in 2018 to 15.95\% in 2022. 
Although the difference in mean shares before and after the break was not statistically significant (Welch's $t=-2.22$, $p=0.081$), the post-break trend was significantly negative (slope $=-0.87$ percentage points per year, $p=0.007$). 
This pattern suggests a gradual decline in the USA's share of global researcher inflows rather than an immediate reduction following the policy change.

The composition of US inflows also shifted during this period. Compared with 2012--2016, the shares of incoming researchers from China (17.6\% to 19.7\%), India (5.7\% to 7.4\%), and Brazil (1.5\% to 2.5\%) increased, as did those from South Asia (6.5\% to 8.7\%) and South America (3.0\% to 4.5\%). In contrast, the contributions from the EU (22.8\% to 18.6\%), the UK (12.4\% to 11.4\%), and Canada (9.3\% to 8.1\%) declined. Notably, despite China and India accounting for substantial shares of H-1B petitions, their contributions to US researcher inflows increased rather than decreased. Thus, the declining US share of global inflows was accompanied not by a uniform reduction across source countries, but by a shift in the composition of incoming researchers, with smaller contributions from European and Canadian sources. 

\textbf{China's Thousand Talents Program (2008).} China's Thousand Talents Program (TTP), launched in late 2008. TTP was designed to strengthen the national research and innovation capacity by recruiting highly skilled researchers working abroad, particularly those of Chinese origin. To examine whether return migration to China changed following its introduction, we measured the annual return ratio during 2003--2016. The return ratio is calculated as the number of internationally mobile Chinese-origin researchers who returned to China each year among the global inflow to China.

Figure~\ref{h1b_ttp} (b) shows that Return migration increased in two distinct steps rather than through a single transition. The return ratio rose from 6.36\% in 2003 to 7.15\% in 2007, reached 13.58\% in 2012, and increased further to 21.75\% by 2016.  PELT identified breakpoints between 2007 and 2008 and between 2012 and 2013, dividing the series into three periods: pre-policy (2003--2007), early implementation (2008--2012), and mature implementation (2013--2016). The mean return ratio increased from 6.36\% the pre-policy period to 9.97\% during early implementation and 18.38\% during mature implementation (first transition: Welch's $t=-3.12$, $p=0.030$; Mann--Whitney $U=0$, $p=0.008$; second transition: $t=-4.52$, $p=0.004$; $U=0$, $p=0.016$). A one-way ANOVA confirmed significant differences across the three periods ($F=34.10$, $p<0.001$), with Tukey's post hoc test showing that the mature implementation period had a significantly higher return ratio than both earlier periods. 
The first breakpoint coincides with the program's introduction, while the second is temporally consistent with its subsequent expansion, including the introduction of the Young Thousand Talents scheme in 2011.

The geographic composition of returnees remained broadly stable throughout the observation period. The USA accounted for 50--60\% of annual returns, ESEA for 18--22\%, and the EU for 8--12\%. Thus, the increase in return migration primarily reflects a larger volume of returns rather than a substantial change in the geographic origins of returnees. However, because country of origin is defined by first publication affiliation, researchers of Chinese nationality who began their publishing careers abroad are not classified as Chinese-origin researchers in this analysis. As this group represents an important target population of the program, our estimates may understate the increase in return migration to China.

%% file: Discussion/Discussion.tex
\section{Concluding Discussion}
This study examined the destinations of mobile researchers, traced changes in the geography of scientific mobility over time, and assessed its relationship with research capacity and major policy and geopolitical events. The results show that mobility is shaped not only by individual career decisions but also by the research and policy environment in which researchers move.

The share of researchers who never move is consistent with previous bibliometric evidence once differences in sample composition and observation window are considered. Using a comparable affiliation-based classification, ~\citet{sachini2020should} classified 78.3\% of Greek doctoral scholarship holders as static and 21.7\% as mobile, closely aligning with our estimates of 79.9\% and 20.1\%, respectively. In contrast, \citet{robinson2019many} reported a substantially lower proportion of mobile authors based on a shorter observation window that included all publishing authors. This difference highlights the importance of longitudinal career-level observations for capturing researcher mobility. The higher research performance of mobile researchers, particularly returnees, is also consistent with previous findings. \citet{sugimoto2017scientists} and \citet{robinson2019many} reported higher citation impact among mobile researchers, while \citet{zhao2022return} found that German returnees had longer academic careers, a pattern also observed among returnees in our dataset.

Our analysis of post-migration trajectories provides an additional perspective beyond the patterns captured by inflow-based measures. Most internationally mobile researchers remained in their first destination, although retention varied considerably across countries. China exhibited the highest retention, whereas the USA and the UK retained approximately half of their incoming researchers. These differences highlight the distinction between attracting researchers and retaining them over the longer term. The return migration patterns observed in our study also relate to the findings of \citet{zhao2022return}, who reported that approximately one-third of German researchers returned after working in their most common host countries. The comparatively lower retention in the USA and the UK suggests that these destinations may function not only as long-term research destinations but also as intermediate stages in researchers' international careers. 
This distinction has implications for assessing destination attractiveness, as initial inflows alone do not capture the longer-term outcomes of international researcher mobility.

The changing geography of researcher mobility provides further evidence of the decentralization of international scientific mobility~\cite{czaika2018globalisation,yenilmez2026fifty}. Beyond this evidence, our results identify the temporal progression of this shift, and show that the declining share of the USA reflects a relative loss of prominence. 
Meanwhile, the EU emerged as the largest destination, and China became an increasingly prominent destination. Research capacity provides an additional perspective on this geographical distribution: regions with higher R\&D intensity attracted larger shares of mobile researchers, consistent with the findings of \citet{appelt2015factors}. However, changes in R\&D intensity did not closely correspond to changes in inflow shares over time. This suggests that research capacity alone cannot explain the temporal evolution of destination attractiveness.

The event-based analyses suggest that policy and geopolitical developments can coincide with sustained changes in researcher mobility, although these changes are rarely attributable to a single event. The rise in outflows from Russia after the dissolution of the Soviet Union towards multiple destinations, including countries beyond the scope of the relevant US immigration legislation. This indicates a broader geographical reorientation of researcher mobility. Similarly, return migration to China increased in two distinct phases following the introduction and subsequent expansion of the Thousand Talents Program. In contrast, the changes observed around the H-1B cap adjustments appear to have occurred alongside broader shifts in the geography of scientific mobility, particularly the growing prominence of China as a destination. Furthermore, the decline in the US inflow share after 2017 was accompanied by a reduced contribution from European and Canadian researchers, rather than being concentrated among the groups most directly exposed to H-1B restrictions. These findings highlight the difficulty of isolating the influence of individual policy interventions from broader changes in the international research landscape. 

Overall, scientific mobility is shaped not only by individual career decisions but also by evolving research, policy, and geopolitical environments. Although most researchers remain in their country of origin, the destinations of internationally mobile researchers have become increasingly diversified. Patterns of attraction and retention have also diverged, while new destinations such as China have gained prominence over the past two decades. Understanding these dynamics requires tracking researchers across their careers rather than examining migration flows at a single point in time. It also requires considering retention alongside attraction when assessing countries' roles in global scientific mobility.

%% file: Discussion/Limitation.tex
\section{Limitations}
\label{sec:limitations}

Bibliometric data capture mobility through publication affiliations, which indicate where researchers publish rather than reside. Moves by infrequent publishers and researchers leaving academia may therefore go unobserved. Carrying forward affiliations during non-publishing years may also delay the recorded timing of moves.  
 Assigning a single, most frequent affiliation country per year overlooks concurrent affiliations and may understate international mobility. Although dual international affiliations are uncommon among researchers overall~\cite{gomez2026growing}, researchers who hold additional affiliations abroad account for a large share of mobile researchers~\cite{robinson2019many}.
Country of origin is based on the first publication affiliation rather than nationality. This may lead to the misclassification of returning nationals and underestimate return migration, particularly to China \citep{ghorbanpour2025differentiating}. The R\&D analysis is constrained by sparse country-level data, cumulative averaging, and the exclusion of non-reporting countries. 
Future research could combine bibliometric data with migration records, researcher surveys, and institutional data to capture mobility more directly. Further analyses could examine whether these patterns differ across disciplines and gender. They could also incorporate a broader range of policy interventions and geopolitical events across multiple countries to better understand how shifting national priorities and the emergence of a multipolar research landscape reshape global researcher mobility.